\documentclass[11pt,a4paper]{article}

\usepackage[utf8]{inputenc}
\usepackage[T1]{fontenc}
\usepackage{lmodern}
\usepackage[a4paper,margin=2.5cm]{geometry}
\usepackage{amsmath,amssymb}
\usepackage{upgreek}
\usepackage{graphicx}
\usepackage{booktabs}
\usepackage{enumitem}
\usepackage[hidelinks]{hyperref}

\newcommand{\CCE}{\mathrm{CCE}}
\newcommand{\Eb}{E_{\mathrm{b}}}
\newcommand{\aB}{a_{\mathrm{B}}}
\newcommand{\kB}{k_{\mathrm{B}}}
\newcommand{\Fz}{F_0}
\newcommand{\tauR}{\tau_{\mathrm{r}}}
\newcommand{\um}{$\upmu$m}

\title{Two-channel model for the field-assisted recovery of charge collection efficiency in cryogenic single-crystal CVD diamond detectors}
\author{Patrick Asenov$^{1}$, Georgios Provatas$^{1}$, Karla Ivanković Nizić$^{1}$, Milko Jakšić$^{1}$, Donny Cosic$^{1}$\\[0.3em]
\small $^{1}$Ruđer Bošković Institute, Zagreb, Croatia}
\date{}

\begin{document}

\maketitle

\begin{abstract}
Single-crystal chemical vapour deposition (scCVD) diamond detectors lose charge collection efficiency (CCE) below about 120 K, because ion-created electron-hole pairs bind into excitons that do not drift in the applied field. We report ion beam induced charge measurements on a 40$\,$ \um$ $ thick detector between 46 K and room temperature, using protons, helium and carbon ions, with bias fields up to 7.5 V/\um. The CCE curves are described by a two-channel model with a low-field escape channel and a field-assisted tunnelling channel, in which the low-field intercept is set to zero. The model reproduces the order of magnitude of the dissociation field, having as limitation the fact that some of its inputs are not independently constrained.
\end{abstract}

\section{Introduction}

Diamond detectors are attractive for beam loss monitoring in accelerators that operate at cryogenic temperatures, such as the Large Hadron Collider (LHC). At these temperatures, the charge collection efficiency (CCE) of diamond falls strongly and the reduction depends on the ionisation density of the incident radiation. Dense tracks produced by heavy ions lose more charge than the sparse tracks of protons, gamma rays or neutrons. The CCE reduction was first observed for diamond by Jansen \cite{jansen2013thesis,jansen2013jap} and attributed to the formation of excitons, and it was later studied for a 300$,$ \um$ $ thick detector by Cosic et al.\ \cite{cosic2022,cosic2024}. A recent study reports that an applied electric field can restore most of the signal of cryogenically cooled scCVD detectors, with recoveries of up to 100\% \cite{ivankovic2026}.

This works extends the cryogenic IBIC study to a thinner 40$\,$\um$ $ scCVD detector, which can be biased to fields of up to 7.5$\,$V/\um$ $ \cite{ivankovic2026}. The measurement data and the experimental context are taken from the former study \cite{ivankovic2026}, and the present work concentrates on the model that links the measured recovery to the ionisation density of each beam. The model is a phenomenological two-channel description rather than a microscopic theory of exciton dissociation, and we state its assumptions explicitly here.

\section{Experimental setup and samples}

\subsection{Accelerators and microprobe}

The measurements were carried out at the Laboratory for Ion Beam Interactions (LIBI) of the Ruđer Bošković Institute in Zagreb, Croatia. The facility consists of a 6 MV EN Tandem Van de Graaff accelerator and a 1 MV HVEE Tandetron accelerator, which feed nine beam lines with experimental end stations \cite{ivankovic2026}. All experiments were carried out at the heavy-ion nuclear microprobe end station, which is based on a doublet or triplet configuration of Oxford Microbeam lenses and provides beam spots down to 250 nm \cite{jaksic2007}. Data acquisition and scanning control used the in-house software SPECTOR \cite{cosic2019}. A Passivated Implanted Planar Silicon (PIPS) detector served for fine beam rate tuning.

\subsection{Cryogenic chamber}

\begin{figure}[ht]
\centering
\includegraphics[width=0.8\textwidth]{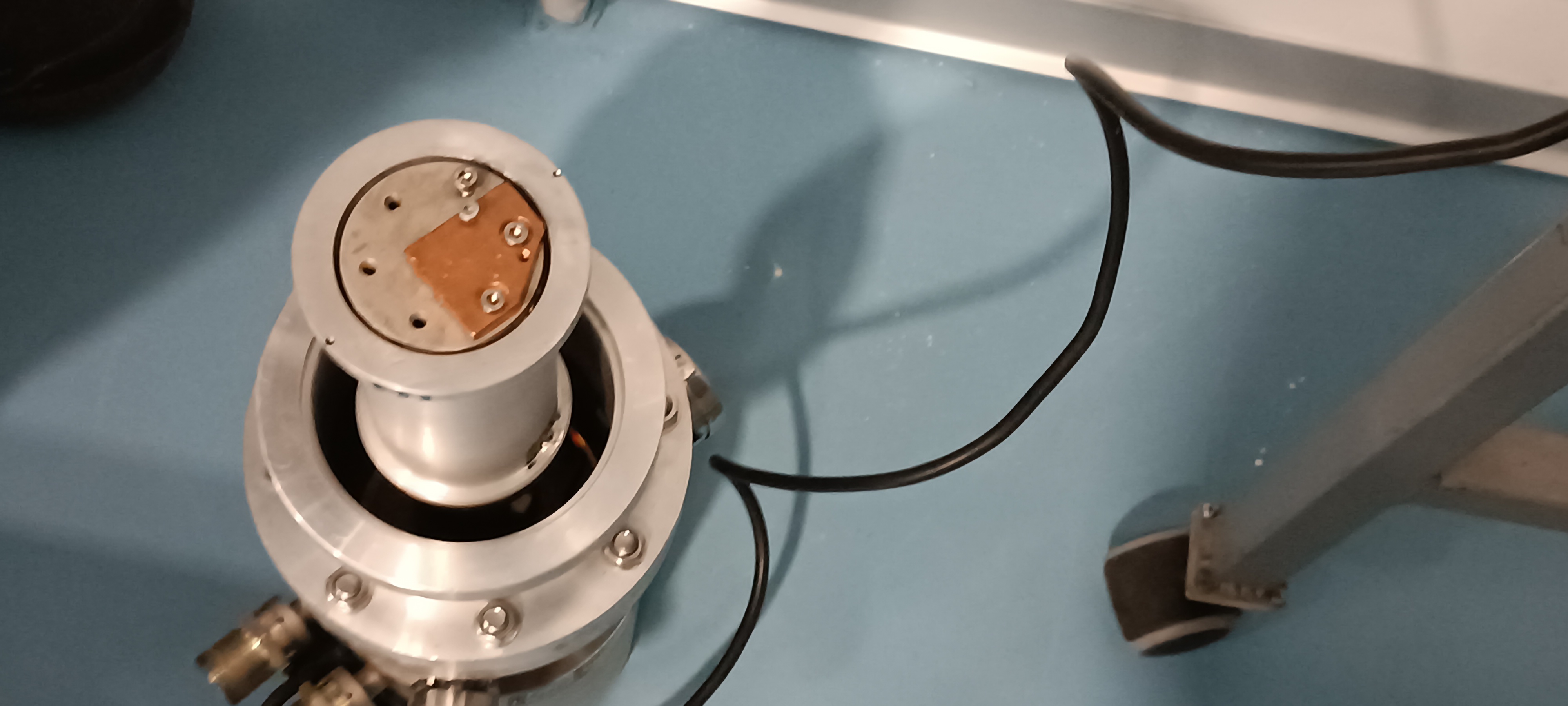}
\caption{Cold head of the cryostat with the copper plate that carried the PCB on which the detector was mounted.}
\label{fig:cryostat}
\end{figure}

\begin{figure}[ht]
\centering
\includegraphics[width=0.8\textwidth]{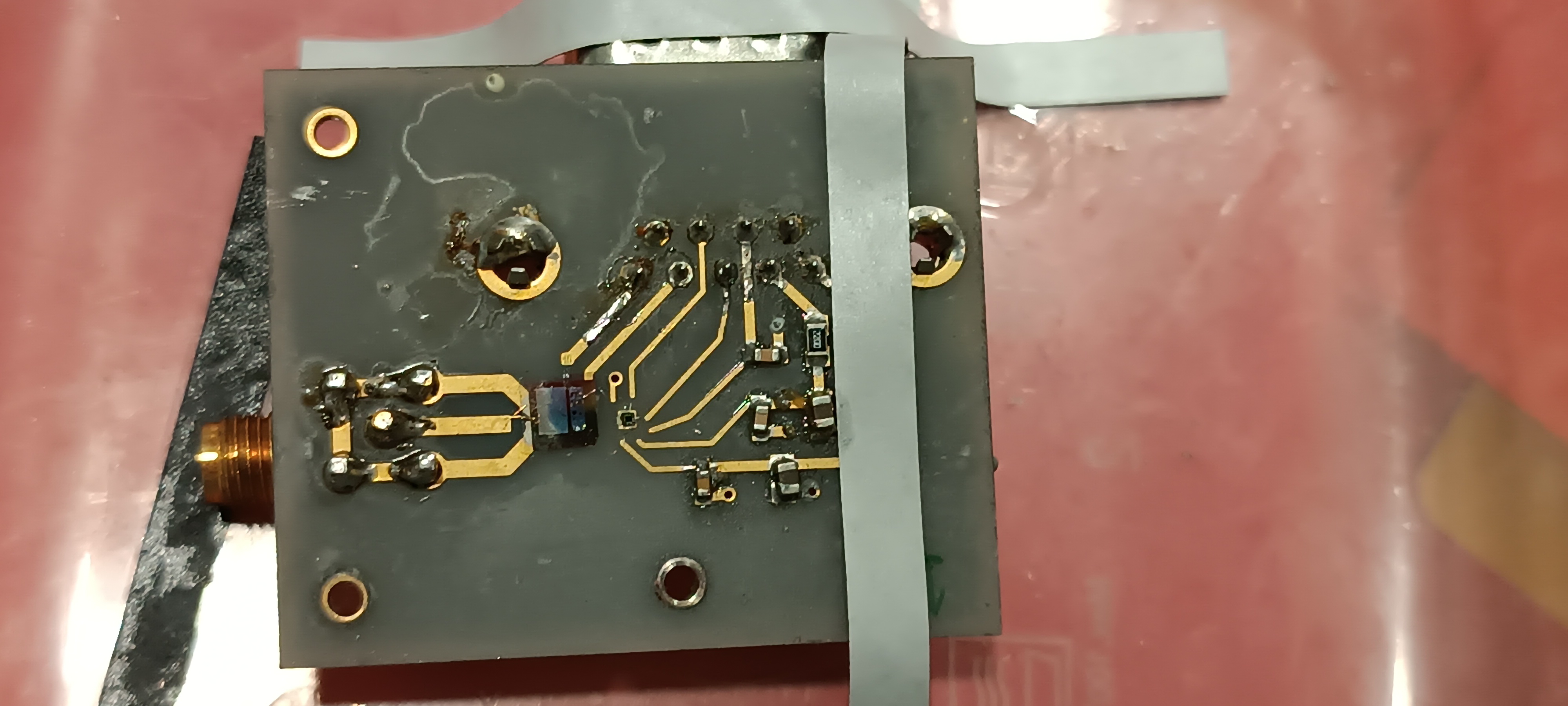}
\caption{The 40 \um$ $ thick scCVD detector mounted on the PCB. Only the planar part on the left of the crystal was used for the measurements.}
\label{fig:pcb}
\end{figure}

The low-temperature IBIC setup was a small chamber of 10 cm internal diameter, mounted at the exit of the main microprobe chamber \cite{ivankovic2026}. A Leybold-Heraeus RPK400 cryocooler was positioned at the end of this chamber and a copper plate in good thermal contact with the cryocooler carried the printed circuit board (PCB) on which the detector was mounted (Figure~\ref{fig:cryostat}). A 25 $\Omega$ resistive heater, connected to a Hameg HMP2030 power supply through a phosphor bronze single lead wire, was regulating the temperature. A Cernox CX-1070 sensor placed on the PCB, a few millimetres from the diamond, was read by a Lake Shore Model 211 temperature monitor and a soft PID controller programmed in EPICS on a Raspberry Pi was driving the heater. This configuration cooled the samples to about 46 K and warmed them back to about 300 K, with a temperature stability of 0.1 K during measurements. The detector was sitting inside a copper housing with a 5 mm diameter hole for the beam, which also acted as a Faraday cage that assisted in noise reduction and in reaching the lowest temperatures (Figure~\ref{fig:pcb}).

\subsection{Detectors}

\begin{figure}[ht]
\centering
\includegraphics[width=0.8\textwidth]{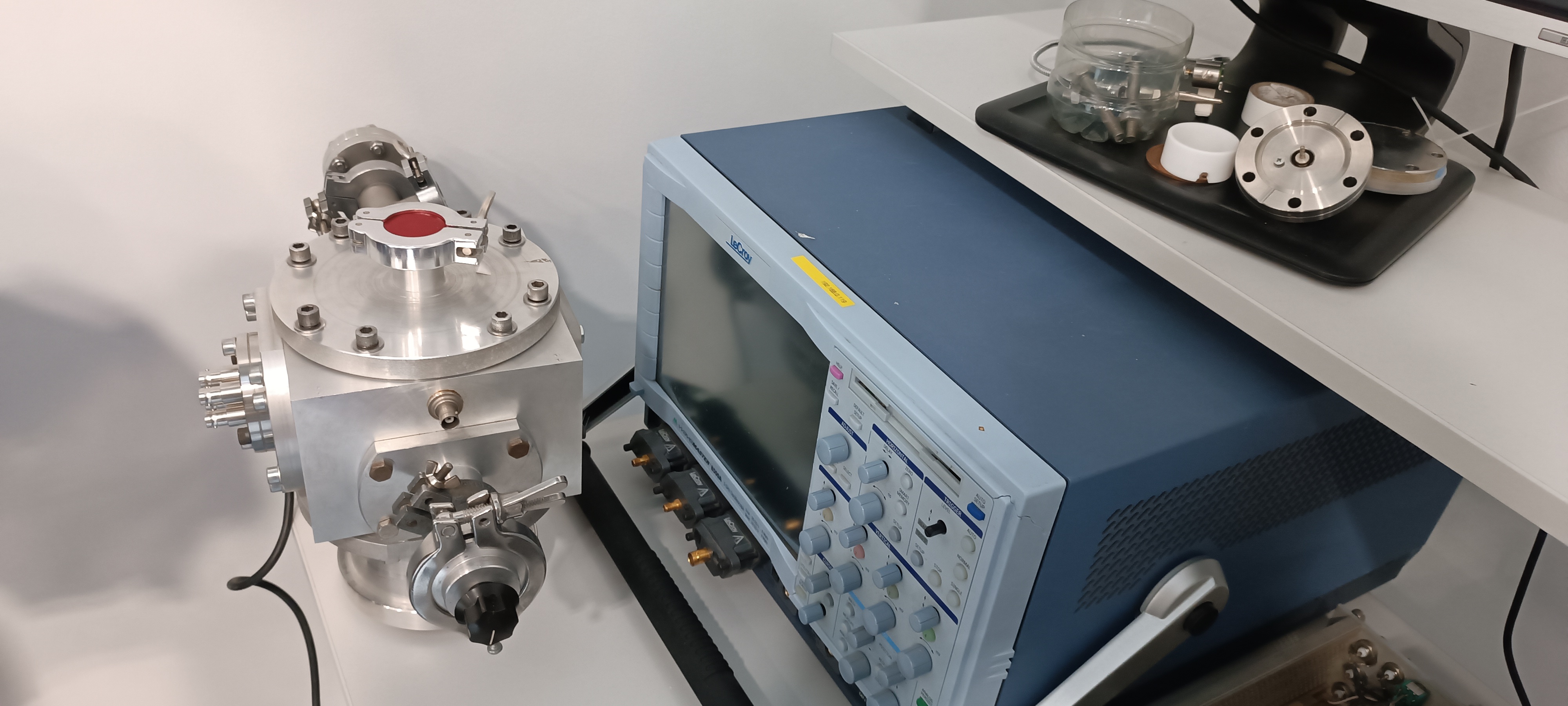}
\caption{Small vacuum chamber and readout electronics on the laboratory bench, shown for the context of the cryogenic setup.}
\label{fig:bench}
\end{figure}

Both detectors were based on electronic-grade scCVD crystals produced by Element Six Ltd., and both were designed at LIBI and metallized at the Diamond Sensors Laboratory of CEA-LIST in Paris \cite{ivankovic2026}. The thin detector, which is the subject of this work, is a $3\times 3$ mm$^2$ diamond with a thickness of 40 \um$ $ and planar aluminium electrodes of 100 nm thickness on the top and bottom surfaces. Only the planar part on the left of the crystal (Figure~\ref{fig:pcb}) was used for the measurements. The detector was mounted on an aluminium nitride ceramic PCB. Other components of the cryogenic setup are shown in Figure~\ref{fig:bench}


\subsection{Read-out electronics and procedure}

For the thin detector (the one whose measurements are used for the model described in this work), the signal was processed by an Ortec 142 charge-sensitive preamplifier followed by an Ortec 572 amplifier and the bias was supplied by an Ortec 710 quad bias supply. Before each series of IBIC measurements, the beam was scanned over the detector without bias to bring it to a reproducible prepolarized state \cite{ramos2022}. During irradiation, the beam rate was kept between 0.1 and 1 kHz, and the peak position of the spectra was monitored in time to detect any drift caused by polarisation. The mean peak position did not vary, so the detector was assumed to remain unpolarized during all irradiations. The sample temperature was held constant during each data acquisition, and several cycles from room temperature down to 46 K and back were performed. The CCE was normalized to the pulse height that the same ion species produced in a Passivated Implanted Planar Silicon detector, using 3.62 eV per pair for silicon \cite{pehl1968} and 13 eV per pair for diamond \cite{aligbloom1975,pan2013}.

\subsection{Ion beams and ionisation density}

Four beams were used: 2 MeV and 3 MeV protons, 3 MeV helium ions and 12.8 MeV carbon ions. The 2 MeV protons stop in the middle of the 40 \um$ $ crystal, at a range of 24.01 \um, whereas the 3 MeV protons are transmitted, with a range of 47.43 \um. The helium and carbon ions both have a range of 5.75 \um, so they probe the same depth. Table~\ref{tab:beams} gives the number of electron-hole pairs and the average ionisation density for each beam, as obtained with SRIM \cite{ziegler2010}.

\begin{table}[ht]
\centering
\begin{tabular}{lcccc}
\toprule
Ion & Energy (MeV) & Range (\um) & e-h pairs & Ionisation density (\um$^{-1}$) \\
\midrule
H  & 2.0  & 24.01 & 153\,846 & 6\,407.6 \\
H  & 3.0  & 47.43 & 156\,615 & 3\,302.0 \\
He & 3.0  & 5.75  & 230\,769 & 40\,133.7 \\
C  & 12.8 & 5.75  & 984\,615 & 171\,237.4 \\
\bottomrule
\end{tabular}
\caption{Beams used on the 40 \um$ $ detector, with SRIM ranges and the numbers of electron-hole pairs created at 13 eV per pair \cite{ivankovic2026,ziegler2010}.}
\label{tab:beams}
\end{table}

\section{The two-channel exciton dissociation model}

\subsection{Overview}

The model distinguishes two ways in which an exciton, created in a track, can contribute charge to the readout. In the low-field channel, a fraction $w$ of the bound charge escapes when the field drives the carriers out of the track faster than they are lost to recapture. In the tunnelling channel, the remaining fraction $1-w$ dissociates by thermal activation and by field-assisted tunnelling, and it competes with recombination during the lifetime of the exciton. The two channels are treated as independent for mathematical simplicity (even though they may be correlated in reality), and their weighted sum gives the CCE. In the main version of the model the low-field intercept is set to zero, so that
\begin{equation}
\CCE(E) = \CCE_0 + (CCE_{100} - CCE_0)\Bigl[\,w\,L(E) + (1-w)\,R_{\mathrm{tun}}(E)\Bigr], \CCE_0 = 0, \CCE_{100} = 100
\label{eq:cce}
\end{equation}
Here $E$ is the bias field in V/\um. The saturation value of 100\% is an assumption: it takes full charge collection at high field, relative to the silicon pulse-height reference, as the plateau. The plateau agreement reported below is therefore built into the model and is not an independent test; the test is the rising part of the curve. The low-field fraction is
\begin{equation}
L(E) = \frac{E}{E+E_\mathrm{s}},
\label{eq:low}
\end{equation}
where $E_\mathrm{s}$ is the field at which the escape and loss rates are equal. The tunnelling fraction is normalized so that it vanishes at zero field:
\begin{equation}
R_{\mathrm{tun}}(E) = \frac{f(E) - f(0)}{1 - f(0)}, \qquad f(E) = \frac{\Gamma(E)}{\Gamma(E) + 1/\tauR},
\label{eq:rtun}
\end{equation}
where $\Gamma(E)$ is the total dissociation rate. The function $f(E)$ is the probability that an exciton dissociates before it recombines, with $\tauR = 14$ ns the exciton recombination time \cite{jansen2013thesis}. The model was first written with a free intercept $\CCE_0$ in front of the bracket. That form is recovered by replacing $100$ with $100-\CCE_0$ and adding $\CCE_0$, and it is used only for the comparison later.

\subsection{Dissociation rate}

The total dissociation rate is the sum of a thermal and a tunnelling rate,
\begin{equation}
\Gamma(E) = \Gamma_{\mathrm{th}} + \Gamma_{\mathrm{F}}(E),
\label{eq:gamma}
\end{equation}
with the thermal part
\begin{equation}
\Gamma_{\mathrm{th}} = \nu_0 \exp\!\left(-\frac{\Eb}{\kB T}\right), \qquad \nu_0 = \frac{1}{0.82\ \mathrm{ps}},
\label{eq:thermal}
\end{equation}
where the attempt frequency $\nu_0$ is taken from Sauer \cite{sauer2021}. The tunnelling part is the hydrogenic Stark result \cite{landau1977}, written in terms of the zero-field binding energy $\Eb = 80$ meV \cite{dean1965} and the Bohr radius $\aB = 1.58$ nm \cite{takahashi2007},
\begin{equation}
\Gamma_{\mathrm{F}}(E) = \frac{2\Eb}{\hbar}\,\frac{4\Fz}{E}\,\exp\!\left(-\frac{2\Fz}{3E}\right), \qquad \Fz = \frac{2\Eb}{e\,\aB} \approx 101\ \mathrm{V}/\upmu\mathrm{m}.
\label{eq:tunnel}
\end{equation}
The derivation of the exponent and of the prefactor is given in Appendix~\ref{app:derivation}. The field $\Fz$ is the field at which the potential drop across one Bohr radius equals $2\Eb$, and it is twice the field $\Eb/(e\aB) \approx 50.6$ V/\um$ $ that follows from the same parameters.

\subsection{Escape scale}

\begin{figure}[ht]
\centering
\includegraphics[width=0.8\textwidth]{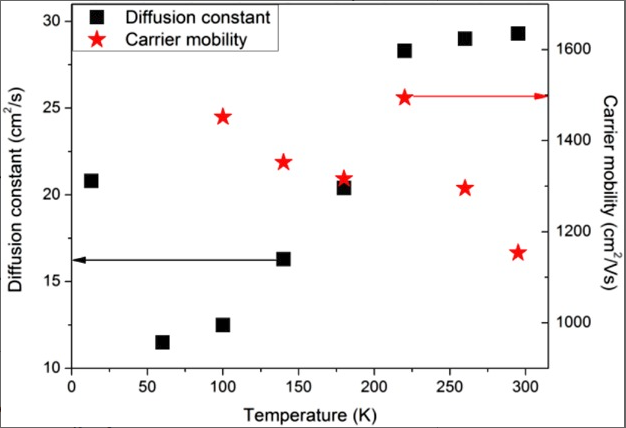}
\caption{Diffusion constant and carrier mobility as a function of temperature, reproduced from Figure 2 of Kozák et al.\ \cite{kozak2013}.}
\label{fig:diffusion}
\end{figure}

The escape scale is $E_\mathrm{s} = k_\mathrm{L}\,\ell/\mu$, where $k_\mathrm{L}$ is the loss rate, $\ell$ is the carrier escape length, and $\mu$ is the carrier mobility at the sample temperature. For the loss rate we use an exciton recapture term, $k_\mathrm{L} = \sigma_X v_{\mathrm{rel}}(T)\,\langle n_{\mathrm{peak}}\rangle$, with $\sigma_X \approx 6\times 10^{-14}$ cm$^2$ and $v_{\mathrm{rel}}(T) = 10^7\sqrt{T/300}$ cm/s \cite{sauer2021}. The track density at formation follows from the electron-hole pair density of the SRIM profile, $n_{\mathrm{peak}}(z_i) = S(z_i)/(w_{\mathrm{eh}}\,\pi r^2)$, where $S(z_i)$ is the electronic stopping power in depth bin $i$, $w_{\mathrm{eh}} = 13$ eV per pair, and $r^2 = r_0^2 + 4Dt$ with $r_0 = 2$ nm, $t = 0.1$ ns and $D = 2.5$ cm$^2$/s. The value of $D$ is the lower limit of the range that we considered for the model of Sauer \cite{sauer2021}, and the diffusion coefficient as a function of temperature is shown in Figure~\ref{fig:diffusion}, which is Figure 2 of Kozák et al.\ \cite{kozak2013}. (Our temperatures don't correspond to any point on it, and due to the unusual trend of $D$ as a function to $T$, an extrapolation isn't very straightforward. Nevertheless, the model describes the data for the lower limit of the range.) The average $\langle n_{\mathrm{peak}}\rangle$ is weighted by the charge fraction $q_i = S(z_i)\Delta z_i/\sum_j S(z_j)\Delta z_j$ of each bin. The escape length is taken as the charge-weighted axial root-mean-square depth spread,
\begin{equation}
\ell = \sqrt{\sum_i q_i\,(z_i - \bar z)^2}, \qquad \bar z = \sum_i q_i z_i,
\end{equation}
and the mobility is the Jansen fit for electrons with neutral-impurity and acoustic-phonon scattering \cite{jansen2013thesis}:
\begin{equation}
\mu(T) = \left[\frac{1}{\mu_{\mathrm{NIS}}} + \frac{1}{\mu_{\mathrm{APS},300}\,(T/300\ \mathrm{K})^{\alpha}}\right]^{-1}, \mu_{\mathrm{NIS}} = 3058,\ \mu_{\mathrm{APS},300} = 1410\ \mathrm{cm^2\,V^{-1}\,s^{-1}},\ \alpha = -1.87
\end{equation}
We use the electron mobility because electrons are the faster carrier, so the escape scale is the more favourable case. Table~\ref{tab:es} lists the resulting values. The axial root-mean-square spread of the SRIM profiles is 1.54 \um$ $ for carbon, 1.60 \um$ $ for helium, 11.62 \um$ $ for 3 MeV protons and 7.24 \um$ $ for 2 MeV protons. These values are used as the escape lengths. None of the values in Table~\ref{tab:es} was fitted to the CCE data.

\begin{table}[ht]
\centering
\begin{tabular}{lcc}
\toprule
Beam & Temperature (K) & $E_\mathrm{s}$ (V/\um) \\
\midrule
12.8 MeV C & 51 & 0.7555 \\
3 MeV He   & 49 & 0.1774 \\
3 MeV H    & 51 & 0.1294 \\
2 MeV H    & 56 & 0.1562 \\
\bottomrule
\end{tabular}
\caption{Escape scales from the recapture estimate, with $D = 2.5$ cm$^2$/s and the electron mobility. These values are computed from the inputs listed above.}
\label{tab:es}
\end{table}

\section{Fit procedure and results}
\label{sec:fit}

\subsection{Data and comparison metric}

The CCE data are the positive-field points of the recovery curves of the previous group's paper \cite{ivankovic2026}. The fits are unweighted, and the quality of each description is reported as the root-mean-square error,
\begin{equation}
\mathrm{RMSE} = \sqrt{\frac{1}{N}\sum_{i=1}^{N}\bigl(\CCE_{\mathrm{model},i} - \CCE_{\mathrm{data},i}\bigr)^2}.
\end{equation}
The temperature used for each beam is the value listed in Table~\ref{tab:es} (49 K to 56 K). The thermal rate in Eq.~\eqref{eq:thermal} is about $1.5\times 10^{4}$ s$^{-1}$ at 51 K, which is far below $1/\tauR \approx 7\times 10^{7}$ s$^{-1}$. The thermal channel therefore contributes appreciably only near 120 K, where it reaches about $5\times 10^{8}$ s$^{-1}$, and at the temperatures of the present fits the field-assisted channel controls the recovery.

\subsection{Main model}

The main model uses Eq.~\eqref{eq:cce} with no fitted intercept. The mixing weight $w$ is not fitted; it is scanned over three fixed values, namely $w = 0.50$, $0.66$ and $0.75$. The value 0.66 is the reference case, because earlier fits suggested that the best $w$ lies between about 0.6 and 0.8, and the other two values are sensitivity cases rather than physical constants. Table~\ref{tab:main} gives the RMSE of the main model for each $w$, together with the RMSE of a stretched-exponential comparison fit, which uses three free parameters per beam. The comparison fit is the stretched exponential
\begin{equation}
\CCE(E) = \CCE_0 + (100 - \CCE_0)\left[1 - \exp\!\left(-\left(\frac{E}{E_{\mathrm{th}}}\right)^{\gamma}\right)\right],
\label{eq:stretch}
\end{equation}
where $E_{\mathrm{th}}$ is a threshold field and $\gamma$ is the stretching exponent, and $\CCE_0$ is the zero-field intercept. This is the best mathematical description of the data in our set, but it has little physical meaning, because some of the parameters do not correspond to any quantity in the exciton picture.

\begin{table}[ht]
\centering
\begin{tabular}{lcccc}
\toprule
 & \multicolumn{3}{c}{Main model, $\CCE_0 = 0$: RMSE (percentage points)} & Stretched exp. \\
\cmidrule(lr){2-4}
Beam & $w=0.50$ & $w=0.66$ & $w=0.75$ & RMSE \\
\midrule
12.8 MeV C & 9.41  & 6.88  & 7.97  & 2.05 \\
3 MeV He   & 10.03 & 14.49 & 18.34 & 1.96 \\
3 MeV H    & 23.51 & 11.16 & 6.58  & 0.09 \\
2 MeV H    & 14.92 & 5.04  & 3.94  & 2.21 \\
\bottomrule
\end{tabular}
\caption{RMSE of the main model with $\CCE_0 = 0$ for three fixed values of $w$. The last column gives the RMSE of the empirical stretched-exponential fit for comparison.}
\label{tab:main}
\end{table}

\begin{figure}[ht]
\centering
\includegraphics[width=\textwidth]{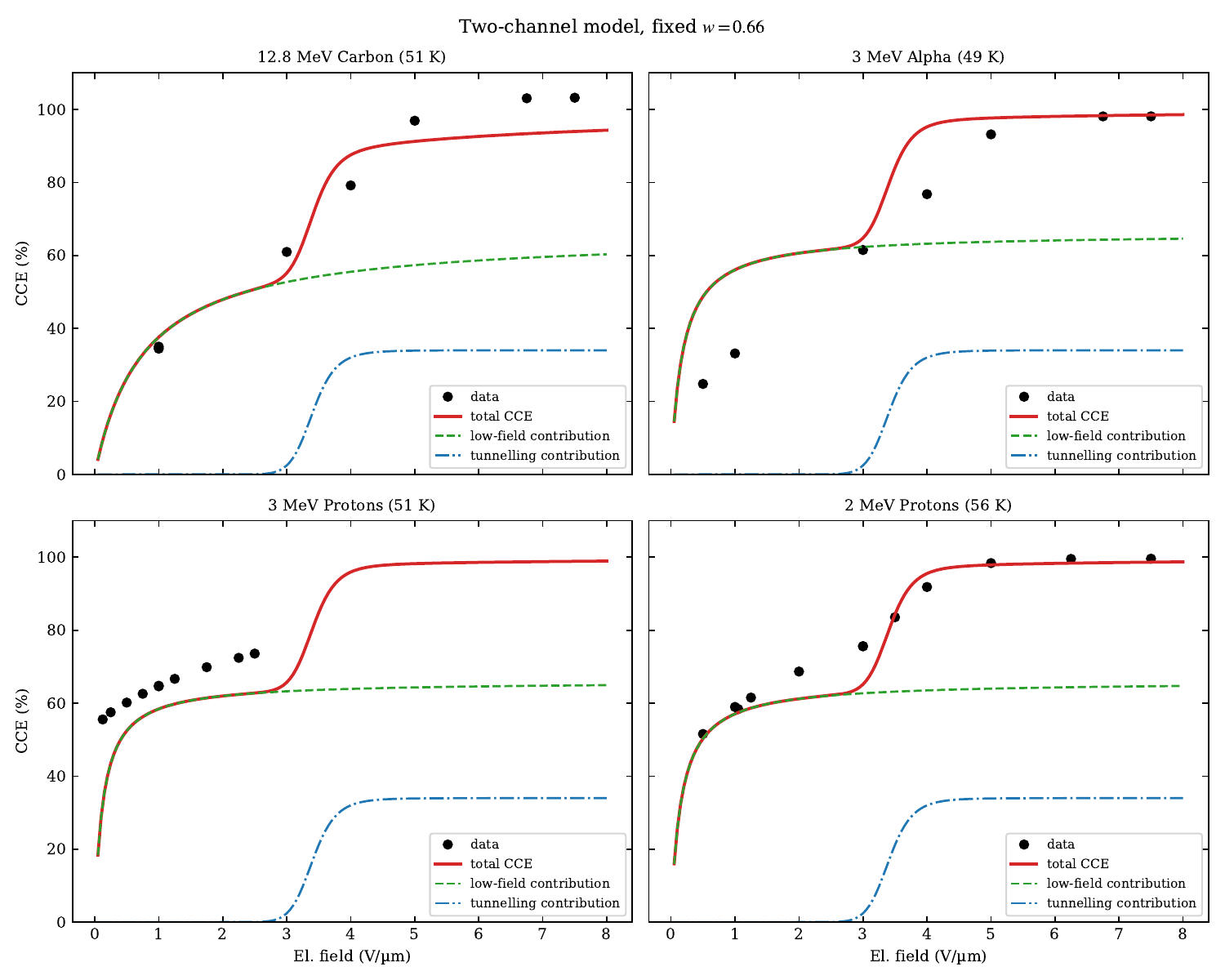}
\caption{Main model with $\CCE_0 = 0$ and $w = 0.66$ for the four beams. Points are the measured CCE. The red curve is the total model, the green curve is the low-field contribution and the blue curve is the tunnelling contribution.}
\label{fig:main}
\end{figure}

The main model with $w = 0.66$ is shown in Figure~\ref{fig:main}. For carbon, the model rises near 3 V/\um$ $ and levels off near 94\%, below the two highest points at about 103\%. For helium the model lies above the two low-field points at 1 V/\um, and it reaches about 98\% at high field, close to the data. For the 3 MeV protons the model lies far below the low-field points, which lie between about 55 and 74\%, and it rises only above 3 V/\um. (At this point, it is worth noting that this particular dataset is considered incomplete and problematic by our group and that we would like to repeat these measurements.) For the 2 MeV protons the model follows the low-field and high-field points reasonably well, but it lies about 10 points below the point at 3 V/\um.

\section{Discussion, assumptions and limitations}
\label{sec:discussion}

The model has several weaknesses that a reader should keep in mind, and we list them here without softening them. First, the weight $w$ is a phenomenological mixing parameter. It was not measured as an exciton fraction, the fits are sensitive to its value, and the reason why the best fits lie between about 0.6 and 0.8 remains unexplained. Second, the escape scale $E_\mathrm{s}$ depends strongly on the choice of loss mechanism. The recombination-limited alternative, $k_\mathrm{L} = 1/\tauR$, gives $E_\mathrm{s}$ values of order $4\times 10^{-4}$ V/\um for carbon, which is about three orders of magnitude below the recapture estimate, so the low-field channel is only meaningful with the recapture assumption. Third, the escape length is the RMS spread of the depth profile, which is not a measured carrier escape distance. Fourth, the track is described by depth-binned, averaged SRIM profiles, so event-level fluctuations, radial transport and time-dependent cloud expansion are not represented. The diffusion coefficient $D = 2.5$ cm$^2$/s is a lower limit that we selected. The escape scale also uses the electron mobility only, and a hole mobility, which is not described by the same fit, would change $E_\mathrm{s}$.

Fifth, the zero-intercept form is a modelling choice. With $\CCE_0 = 0$ the model predicts zero charge collection at zero field, which however we do expect to happen. Sixth, the hydrogenic prefactor and the factor of two in $\Fz$ are estimates. We should keep in mind that the hydrogenic expression is not an exact solution for an exciton in diamond.

Finally, the model does not include the shaping time, the weighting field, carrier trapping or the internal field that results from the polarisation of the detector. The model also gives a dissociation probability, which is not the collected charge by itself. Any mismatch between the predicted and measured curves could therefore come from the read-out, and the present data cannot separate these effects from the physics.

On the other hand, the model has several strengths. It has no free parameters, because almost every input is taken from an independent source. Only the mixing weight $w$ could be treated as a free parameter, and we do not fit it, although with arbitrarily selected $w$ values between 0.6 and 0.7 there is an indication that the model predicts the data well. The model also predicts the correct order of magnitude of the electric field at which exciton dissociation begins. Previously it was argued that this field is much lower than the threshold obtained when the potential gradient across the exciton's Bohr radius equals its binding energy, which is about 50.6 V/\um$ $ for $\Eb = 80$ meV and $\aB = 1.58$ nm \cite{ivankovic2026}. The transition in the model, which lies below about 10 V/\um, is much closer to the transition observed in the data than that threshold, and because the model uses mostly physical inputs, it is an attempt to explain the effect from physics alone.

We should also mention that CCE has been measured at several shaping times, so we don't think that the apparent recovery field depends on the read-out.

\section{Summary and next steps}

We measured the CCE of diamond detectors irradiated with carbon, helium and hydrogen ions at several energies, as a function of the applied electric field. For this data, we built and fitted a two-channel, low electric field and tunneling, exciton dissociation model with a phenomenological mixing weight $w$ and a field-dependent escape scale $E_\mathrm{s}$ for each beam. The fits reproduce the measured curves with $w$ between about 0.6 and 0.8, and the escape scales follow the expected ordering of the ions. The model has weaknesses in the choice of $w$, the loss mechanism, the escape length and the track description, and these are listed above. Its strength is that almost every input comes from an independent source, so the remaining uncertainties can be identified and tested directly.

The next measurements and calculations should address these weaknesses, and we have several ideas how we or our collaborators could proceed. Point uncertainties from the peak fits, the calibration and repeated measurements should be added. Negative-bias point measurements from previous studies could be repeated more systematically, since we have indications that the polarisation effect may depend on the sign of the field. Further ions, such as intermediate-energy helium, lithium and boron, should be added to test whether $w$ depends on the ionisation density, and for all of them the CCE should be measured at very low electric fields with dense point spacing. The Stark prefactor for an exciton in diamond might have to be derived rather than taken from the hydrogenic result. The phenomenological $L(E)$ term might have to be replaced by a recombination formalism that includes the dielectric permittivity and the carrier mobilities, to test whether $w$ can be predicted. Finally, the track model could be extended to include dynamic cylindrical expansion with diffusion.

\appendix
\section{Derivation of the model}
\label{app:derivation}

This appendix collects the derivation of the tunnelling channel, in the order in which the steps are used.

\subsection{Binding energy and Bohr radius}

The Coulomb relation for the binding energy in diamond is
\begin{equation}
\Eb = \frac{e^2}{8\pi\varepsilon_0\varepsilon_r\aB},
\end{equation}
which gives 80 meV for $\aB = 1.58$ nm and $\varepsilon_r = 5.7$, since $e^2/(4\pi\varepsilon_0) = 1.44$ eV nm. In this relation the Bohr radius is the effective one, $\aB = 4\pi\varepsilon_0\varepsilon_r\hbar^2/(\mu e^2)$, which includes the relative permittivity.

\subsection{Field-assisted tunnelling exponent}

Neglecting the Coulomb tail in the barrier, the exciton sees the potential $V = -eFx$ in the field $F$. The classical turning point is $x_t = \Eb/(eF)$. The WKB approximation gives an exponential decay with tunnelling exponent $2\int_0^{x_t}\kappa(x)\,\mathrm{d}x$, where
\begin{equation}
\kappa(x) = \frac{\sqrt{2\mu\left(\Eb - eFx\right)}}{\hbar}.
\end{equation}
The integral is
\begin{equation}
\int_0^{x_t}\sqrt{\Eb - eFx}\,\mathrm{d}x = \frac{2}{3}\,\frac{\Eb^{3/2}}{eF},
\end{equation}
so that the exponent is
\begin{equation}
2\int_0^{x_t}\kappa\,\mathrm{d}x = \frac{4\sqrt{2\mu}\,\Eb^{3/2}}{3\hbar eF} = \frac{2\Fz}{3F}, \qquad \Fz = \frac{2\sqrt{2\mu}\,\Eb^{3/2}}{\hbar e}.
\end{equation}
For the hydrogenic ground state, $\Eb = \hbar^2/(2\mu\aB^2)$, so $\sqrt{2\mu} = \hbar/(\aB\sqrt{\Eb})$. Substituting this into the expression for $\Fz$ gives
\begin{equation}
\Fz = \frac{2\Eb}{e\,\aB}.
\end{equation}
Physically, $\Fz$ is the field at which the potential drop across one Bohr radius equals $2\Eb$.

\subsection{Stark prefactor}

The prefactor is taken from the exact solution of the hydrogen atom in a uniform field, which separates the Schrödinger equation in parabolic coordinates \cite{landau1977}. In atomic units, with $\hbar = e = 1$ and the reduced mass $\mu$ as the unit of mass, the ionisation rate of the ground state is
\begin{equation}
\Gamma_{\mathrm{au}} = \frac{4}{F}\,e^{-2/(3F)}.
\end{equation}
The atomic energy unit is $E_{\mathrm{h}}^{*} = e^2/(4\pi\varepsilon_0\varepsilon_r\aB) = 2\Eb$, and the atomic field unit is $F_{\mathrm{au}} = E_{\mathrm{h}}^{*}/(e\aB) = 2\Eb/(e\aB) = \Fz$. The dimensionless field is therefore $F = E/\Fz$. The atomic time unit is $\hbar/E_{\mathrm{h}}^{*}$, so the rate in SI units is $\Gamma = \Gamma_{\mathrm{au}}\,E_{\mathrm{h}}^{*}/\hbar = \Gamma_{\mathrm{au}}\,(2\Eb/\hbar)$. Then $4/F = 4\Fz/E$ and $2/(3F) = 2\Fz/(3E)$, and the tunnelling rate becomes
\begin{equation}
\Gamma_{\mathrm{F}} = \frac{2\Eb}{\hbar}\,\frac{4\Fz}{E}\,\exp\!\left(-\frac{2\Fz}{3E}\right),
\end{equation}
which is Eq.~\eqref{eq:tunnel}.

\subsection{Dissociation before recombination}

An exciton decays by two competing first-order processes, dissociation and recombination, so that
\begin{equation}
\frac{\mathrm{d}N}{\mathrm{d}t} = -\left(\Gamma + \frac{1}{\tauR}\right)N.
\end{equation}
The probability that dissociation occurs first is
\begin{equation}
f = \int_0^\infty \Gamma\,e^{-(\Gamma + 1/\tauR)t}\,\mathrm{d}t = \frac{\Gamma}{\Gamma + 1/\tauR},
\end{equation}
which is the function used in Eq.~\eqref{eq:rtun}. At zero field a fraction $f(0)$ dissociates anyway, and the field-induced fraction is normalized to the part that is still bound at $E = 0$, which gives $R_{\mathrm{tun}}(0) = 0$ and $R_{\mathrm{tun}} \to 1$ when all excitons dissociate. The expression for $\Gamma_{\mathrm{F}}$ contains $1/E$, but $\Gamma_{\mathrm{F}}(E) \to 0$ as $E \to 0$, because the exponential $\exp(-2\Fz/3E)$ suppresses the prefactor. Thus $\Gamma(0) = \Gamma_{\mathrm{th}}$ and there is no division by zero. In the numerical evaluation, $f(0)$ is computed at $E = 10^{-3}$ V/\um, where the exponent is about $-7\times 10^{4}$ and $\Gamma_{\mathrm{F}}$ is zero to machine precision; this gives $f(0) \approx 10^{-4}$ at 50 K.

\subsection{Escape against loss}

Two channels compete for the bound carrier pair. A pair either escapes with rate $k_E$ or it is lost by rebinding or recombination with rate $k_L$, so that
\begin{equation}
P_{\mathrm{esc}} = \frac{k_E}{k_E + k_L}.
\end{equation}
Field-driven escape means drift at speed $\mu E$ over the track scale $\ell$, so $k_E = \mu E/\ell$. Substituting gives
\begin{equation}
P_{\mathrm{esc}} = \frac{\mu E\,\ell}{\mu E\,\ell + \ell k_L} = \frac{E}{E + E_\mathrm{s}}, \qquad E_\mathrm{s} = \frac{k_L\,\ell}{\mu},
\end{equation}
which is Eq.~\eqref{eq:low}. At $E = E_\mathrm{s}$ half of the charge escapes, and the curve rises gradually at low field, with no exponential threshold.

\subsection{Combining the channels}

A fraction $w$ of the bound charge follows the low-field escape, and the rest, $1-w$, follows the tunnelling fraction $R_{\mathrm{tun}}(E)$. The channels are treated as independent processes for simplicity and their weighted sum gives Eq.~\eqref{eq:cce} with $\CCE_0 = 0$.

\end{document}